\documentclass[a4paper, 10pt, twocolumn]{article} 
\usepackage[british]{babel}
\usepackage{microtype}
\usepackage{amsmath,amsfonts,amsthm}
\usepackage[svgnames,table]{xcolor}
\definecolor{GammaDarkGreen}{rgb}{0.113,0.278,0.2745}
\definecolor{GammaCharcoal}{rgb}{0.0706, 0.0706, 0.0706}
\definecolor{GammaRed}{HTML}{B71325}
\definecolor{GammaGreen}{HTML}{004846}
\usepackage{booktabs}
\usepackage{lastpage}
\usepackage{graphicx}
\usepackage{enumitem}
\setlist{leftmargin=*,itemsep=0.4ex,parsep=0ex,topsep=0.8ex,partopsep=0ex}
\setlist[itemize]{label=\color{GammaRed}$\triangleright$}
\usepackage{sectsty}
\chapterfont{\normalfont\Large\color{GammaRed}}
\sectionfont{\normalfont\Large\color{GammaRed}}
\subsectionfont{\normalfont\large\color{GammaCharcoal}}
\subsubsectionfont{\normalfont\normalsize\color{GammaGreen}}

\usepackage{subfig}

\usepackage{caption}
\DeclareCaptionLabelFormat{abbrevfig}{\color{GammaRed}Fig.\ #2}
\DeclareCaptionLabelFormat{abbrevtab}{\color{GammaRed}Tab.\ #2}
\usepackage[pdftex]{hyperref}
\pdftrailerid{}
\hypersetup{colorlinks=true,linkcolor=GammaDarkGreen,citecolor=GammaDarkGreen,filecolor=GammaDarkGreen,urlcolor=GammaDarkGreen}

\addto\extrasenglish{%
}

\usepackage{geometry}
\usepackage[utf8]{inputenc}
\usepackage[T1]{fontenc}
\IfFileExists{nimbusmononarrow.sty}{\usepackage{nimbusmononarrow}}{}
\usepackage{tgheros}
\usepackage{sansmath}
\usepackage{fancyhdr}
\usepackage{titling}

\newcommand{\authorstyle}[1]{{\large\color{GammaCharcoal}#1}}
\newcommand{\institution}[1]{{\footnotesize\itshape\color{GammaDarkGreen}#1\/}}

\pretitle{%
    \noindent
    \begin{minipage}[t]{0.63\textwidth}\vspace{20pt}
        \LARGE\color{GammaRed}
}

\posttitle{%
    \end{minipage}%
    \hfill
    \begin{minipage}[t]{0.33\textwidth}\vspace{-50pt}
        \raggedleft
        \includegraphics[width=\linewidth]{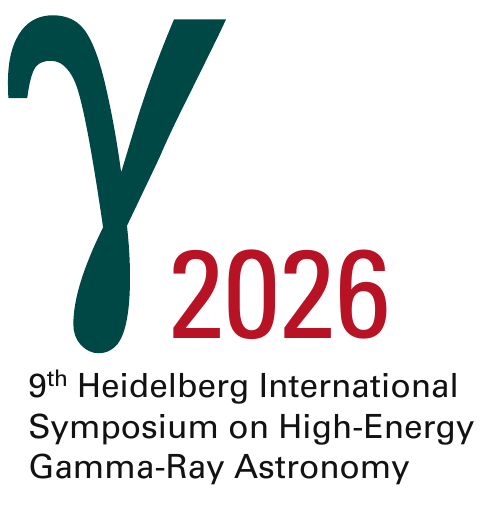}
    \end{minipage}%
}

\preauthor{\color{GammaDarkGreen}}
\postauthor{}
\predate{\begin{flushleft}\large\color{GammaRed}}
\postdate{\par\end{flushleft}}

\usepackage{lettrine}
\usepackage{xstring}
\newcommand{\initial}[1]{\lettrine[lines=2,findent=4pt,nindent=0pt]{\color{GammaRed}\emph{#1}}{}}
\newcommand{\lettrineabstract}[1]{\StrLeft{#1}{1}[\firstletter]\initial{\firstletter}\emph{{\StrGobbleLeft{#1}{1}}}}

\usepackage[backend=bibtex,style=numeric-comp,sorting=none,giveninits=true,citestyle=numeric-comp]{biblatex}
\usepackage[autostyle=true]{csquotes}

\usepackage{xspace}
\usepackage{amssymb}

\title{
    Gamma-ray emission from\\young stellar ecosystems
}

\author{
	\authorstyle{Lars Mohrmann}
	\newline\newline
    {\footnotesize
        \institution{Max-Planck-Institut f\"ur Kernphysik, Saupfercheckweg 1, 69117 Heidelberg, Germany}
    }\\
}

\date{\today}
\newcommand{\website}{\href{https://plan.events.mpg.de/event/543/}{Proceedings of the 9th Heidelberg Gamma-Ray Symposium}}

\newcommand{\hess}{H.E.S.S.\xspace}
\newcommand{\gam}{$\gamma$\xspace}
\newcommand{\fermilat}{\emph{Fermi}-LAT\xspace}
\newcommand{\wld}{Westerlund~1\xspace}
\newcommand{\tdorc}{30~Dor~C\xspace}

\AtEveryBibitem{%
  \ifentrytype{article}{%
    \clearfield{title}%
  }{}%
}

\renewbibmacro{in:}{%
  \ifentrytype{article}{}{\printtext{\bibstring{in}\intitlepunct}}}

\begin{document}
\sansmath\maketitle
\thispagestyle{fancy}

\lettrineabstract{Young stellar ecosystems -- aggregations of massive stars and the ambient medium influenced by them -- have emerged as powerful accelerators of cosmic rays, as revealed through $\gamma$-ray observations. In this contribution, I review the current observational perspective, covering $\gamma$-ray energies from the GeV up to the PeV domain. Several prominent star clusters are discussed in detail: Westerlund~1, the most massive young star cluster in the Milky Way; the enigmatic Cygnus region hosting the Cygnus OB2 association; the 30 Doradus region in the Large Magellanic Cloud, containing the super star cluster R136 and the X-ray superbubble 30~Dor~C; and the Galactic mini-starburst W43.}

\section{Introduction}
The origin of cosmic rays (CRs) in our Galaxy, in particular those with energies $\gtrsim$100\,TeV, is still an open question.
In recent years, young massive star clusters (YMSCs) have received increased attention as candidate sources of these particles.
While the notion that massive stars and their powerful winds may be efficient CR accelerators is not new (e.g.\ \cite{Cesarsky1983,Bykov1992,Hidgon1998,Klepach2000,Bykov2001,Parizot2004}), there used to be, until recently, little observational evidence.
This situation has changed dramatically in the last $\sim$15~years, with the detection of \gam-ray emission from the vicinity of a series of YMSCs, including \wld \cite{HESS_Wd1_2012,Ohm2013,HESS_Wd1_2022}, Westerlund~2 \cite{HESS_Wd2_2007,HESS_Wd2_2011,Yang2018}, and Cygnus~OB2 \cite{FermiLAT_Cygnus_2011,HAWC_Cygnus_2021,LHAASO_Cygnus_2024}.
In turn, this has led to a wealth of new theoretical studies that attempt to interpret the observational data (e.g.\ \cite{Bykov2018,Aharonian2019,Gupta2020,Morlino2021,Tatischeff2021,Vieu2022,Vieu2023,Blasi2024,Bhadra2024,Haerer2025,Sushch2025}).

\begin{figure}
    \centering
    \includegraphics[width=8cm]{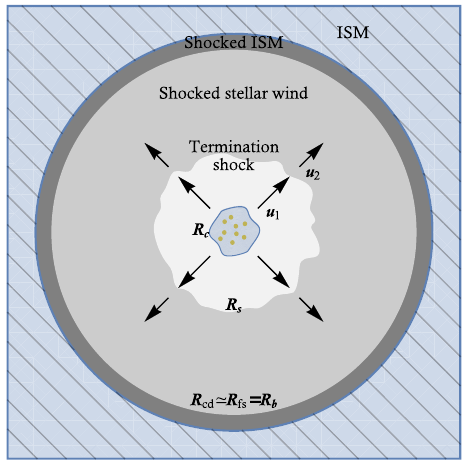}
    \caption{
        Simplified picture of a superbubble around a YMSC.
        Taken from \cite{Morlino2021}.
    }
    \label{fig:cow}
\end{figure}

Fig.~\ref{fig:cow} shows a simplified theoretical picture of a YMSC and its surroundings, often called a superbubble (SB).
For clusters that are compact enough -- typically a few pc in diameter -- the winds of the individual stars can combine to form a collective, supersonic wind, which initially streams outwards freely.
The wind forms a wind termination shock (WTS), which heats up the material and leads to the formation of a hot, low-density bubble surrounded by a dense shell of swept-up interstellar gas.
Particle acceleration can occur in several ways in such systems, e.g.\ at shocks forming in the interactions of winds from individual stars (e.g.\ \cite{Reimer2006}), at the WTS of the collective cluster wind (e.g.\ \cite{Gupta2020,Morlino2021}), or in the turbulent, magnetised medium inside the SB \cite{Vieu2022}.
Another promising possibility to reach high CR energies seem to be supernova explosions of stars inside the cluster, which lead to shocks that can expand very fast in the low-density medium (e.g.\ \cite{Bykov2018,Vieu2023,Sushch2025}).
To acknowledge that in many of these scenarios the CR acceleration and subsequent \gam-ray emission is not necessarily linked with the YMSC itself but rather with its surroundings, the term ``young stellar ecosystem'' has been coined \cite{Haerer2026}.

This article attempts to summarise the current observational perspective, with a strong focus on \gam-ray observations specifically.
A review of advancements in the theoretical modelling is beyond the scope of this work.

\section{YMSCs in the GeV domain}
\begin{figure*}
    \centering
    \includegraphics[width=16cm]{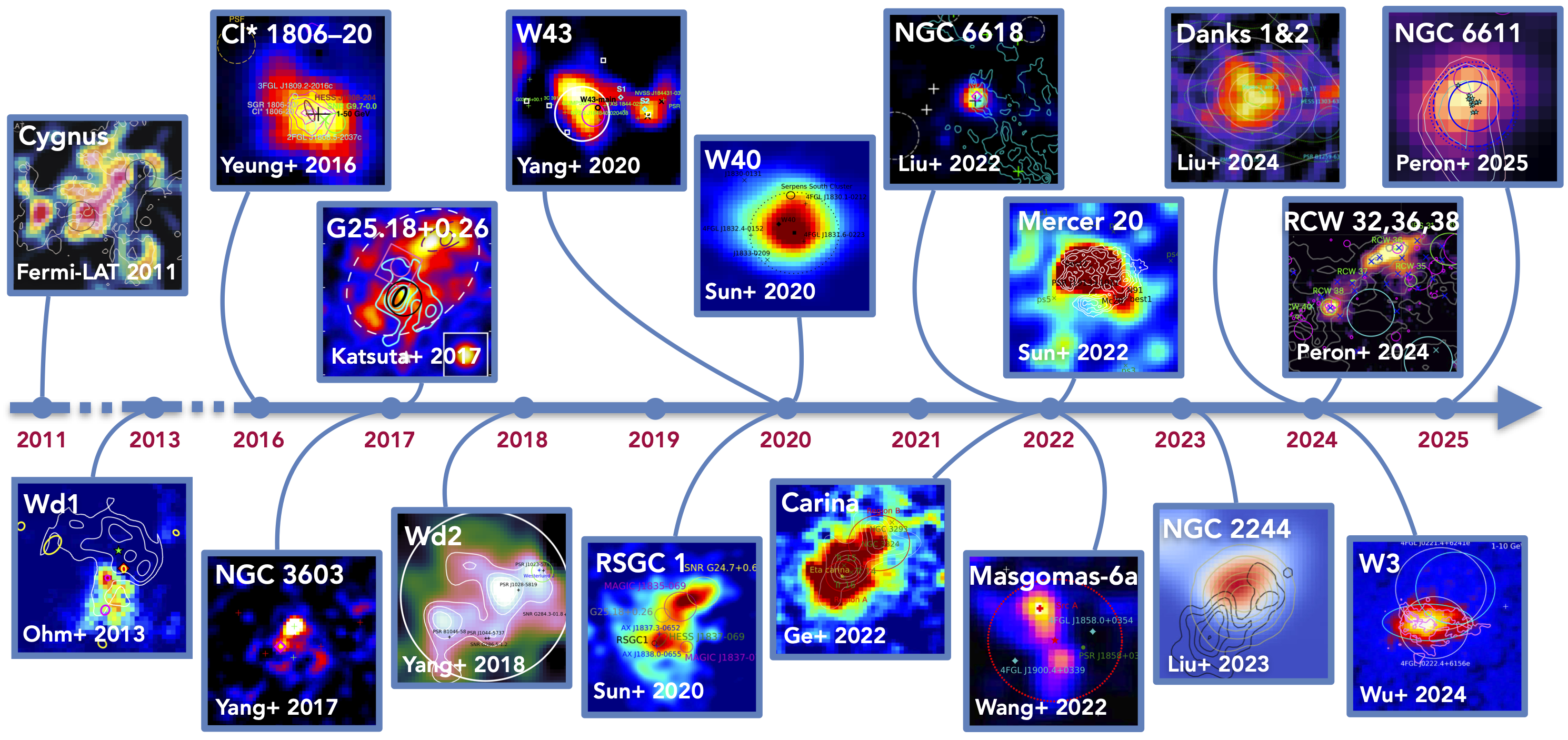}
    \caption{
        Overview of YMSCs detected in the GeV domain with \fermilat.
        References: \cite{FermiLAT_Cygnus_2011,Ohm2013,Yeung2016,Yang2017,Katsuta2017,Yang2018,Yang2020,Sun2020,Sun2020a,Ge2022,Liu2022,Sun2022,Wang2022,Liu2023,Liu2024,Wu2024,Peron2024,Peron2025}.
    }
    \label{fig:GeV_overview}
\end{figure*}

The first detections of GeV \gam-ray emission from the vicinity of YMSCs date back to the beginning of the last decade, starting with the discovery of the well-known ``Cygnus cocoon'' \cite{FermiLAT_Cygnus_2011} and diffuse GeV emission near \wld \cite{Ohm2013}.
The development picked up speed around 10~years ago, with diffuse GeV \gam-ray emission detected from a total of 18 more clusters until 2025, all with the \fermilat space telescope; Fig.~\ref{fig:GeV_overview} provides a graphical overview and references to the respective publications.
The emission is typically extended on angular scales of some ten arcmin.
While some of the claimed associations are likely spurious and an object other than the YMSC is responsible for the \gam-ray emission, the wealth of detections is a strong indicator that CR acceleration is a common phenomenon in young stellar ecosystems.

With this rich sample of GeV-detected YMSCs, it is possible to investigate specific aspects in more detail -- for example the capability of stellar winds, rather than supernovae occurring in the star cluster, to accelerate CRs.
This can be studied by considering very young ($\lesssim 3$\,Myr) star clusters, in which no supernovae should have happened.
For instance, a recent study has reported the detection of GeV \gam-ray emission from 3 very young clusters along the Vela molecular ridge (RCW~32, RCW~36, and RCW~38) \cite{Peron2024}.
Adopting, since the YMSCs are still embedded in the molecular clouds that they formed from, a hadronic scenario, the authors infer that $\gg$1\% of the mechanical power of the stellar winds is converted into CRs.
Extrapolating to the population of very young star clusters in the Milky Way, they furthermore conclude that these contribute 1--10\% of the total Galactic CR luminosity.

In line with these findings, another study reported a significant spatial correlation between H\textsc{ii} regions -- i.e.\ regions with a high star formation rate -- and unidentified \fermilat sources \cite{Peron2024a}.
This is another indication that YMSCs are capable of accelerating CRs already in the first stages of their evolution.
The result is consistent with a measurement of a harder slope of diffuse \gam rays near H\textsc{ii} regions, as reported in \cite{Liu2022a}.

\section{Milky Way's most massive young star cluster: \wld}
\wld is the most massive known young star cluster in our Galaxy.
It lies at a distance of $\sim$4\,kpc \cite{Negueruela2022,Navarete2022} and hosts a wealth of powerful stars, among them a staggering 24~Wolf-Rayet stars, 4 red supergiants, 6 yellow hypergiants, and a luminous blue variable \cite{Clark2005}.
In total it comprises of ten thousands of stars, and its mass has been estimated to lie between $5\times10^4$ and $10^5\,M_\odot$ \cite{Clark2005,Brandner2008}.
Remarkably, despite this large number of stars, the cluster is very compact -- only a few pc across.
This implies that the winds of the individual stars very likely superimpose to form a collective wind.
Furthermore, given a cluster age of 4--5\,Myr, several supernovae are expected to have occurred already.
Altogether, this leads to a time-averaged mechanical wind power of $\sim$a few $10^{39}\,\mathrm{erg}\,\mathrm{s}^{-1}$ \cite{Haerer2023}.
It is worth noting that this energy output is maintained by the cluster for millions of years, i.e.\ much longer compared to the case of a single supernova remnant shock wave.

\subsection{\wld with \hess}
\begin{figure}
    \centering
    \includegraphics{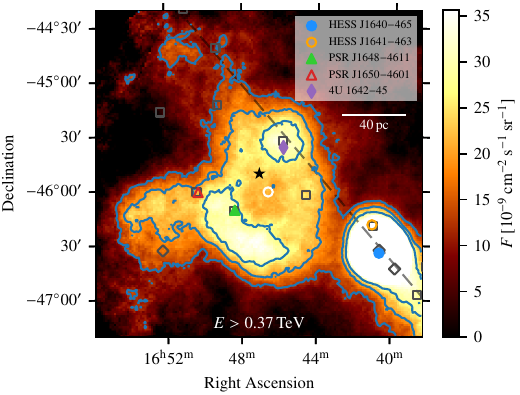}
    \caption{
        \hess TeV \gam-ray flux map of the region surrounding \wld.
        The position of the star cluster is marked by the star symbol.
        The very bright sources in the lower right part of the map are unrelated.
        The Galactic plane is indicated by the dashed grey line.
        Taken from \cite{HESS_Wd1_2022}.
    }
    \label{fig:wd1_hess_flux_map}
\end{figure}

TeV \gam-ray emission surrounding \wld has first been reported by \hess in 2012 \cite{HESS_Wd1_2012}.
An updated study, based on a more than four-fold increase in exposure as well as improved analysis techniques, was presented in 2022 \cite{HESS_Wd1_2022}; a flux map of the region around the cluster is displayed in Fig.~\ref{fig:wd1_hess_flux_map}.
Two properties of the detected emission immediately strike the eye: first, it spans over nearly 2$^\circ$, corresponding to around 140\,pc -- implying that the extent of the \gam-ray emission exceeds that of the cluster itself by about two orders of magnitude.
Second, the emission is not peaked at the cluster position, but rather exhibits a ring-like structure, with some bright spots along the ring and a ``bulge'' protruding from it in a direction away from the Galactic plane.
A third striking feature, not visible from the map, is that the energy spectrum of the emission extends to nearly 100\,TeV, marking \wld as an extremely powerful particle accelerator.

A study of the density of the interstellar medium (ISM) around \wld was presented in \cite{HESS_Wd1_2022} as well.
At the distance to the cluster ($d\approx 4\,\mathrm{kpc}$), the overall density is moderate ($\sim$14\,cm$^{-3}$ on average within $1.1^\circ$ from \wld), with much of the gas concentrated in dense clumps -- not unexpected in the environment of a SB and its surroundings.
The lack of a clearly identifiable shell of swept-up gas can be attributed to the large expected size of the SB, which is $\gtrsim100$\,pc for \wld -- comparable to the scale height of the Galaxy.
While the gas density can be higher in dense clumps, the absence of a clear correlation between the location of gas clouds and the \gam-ray emission disfavours a hadronic origin.
This finding is supported by \cite{Haerer2023}, who find that a hadronic interpretation requires a confinement of CR protons that is not feasible under reasonable assumptions about the magnetic field strength.
A leptonic (i.e.\ inverse-Compton) origin of the emission on the other hand appears plausible, requiring an acceleration efficiency of $\lesssim0.3\%$ and a magnetic field of $B\lesssim 2\mu\mathrm{G}$ \cite{Haerer2023}.
In this case, the ring-like morphology can naturally be explained if the acceleration takes place at the cluster WTS, which is expected to lie at a radius comparable to that of the ring \cite{HESS_Wd1_2022}.
The non-observation of an energy-dependent morphology can be accommodated through an interplay between electron cooling and transport \cite{Haerer2023}.

I note that, based on new measurements of the gas density, there are also divergent interpretations of the \gam-ray emission around \wld measured with \hess, see e.g.\ \cite{Sano2026}.

\subsection{\wld with \fermilat}

\begin{figure*}
    \centering
    \includegraphics[width=8cm]{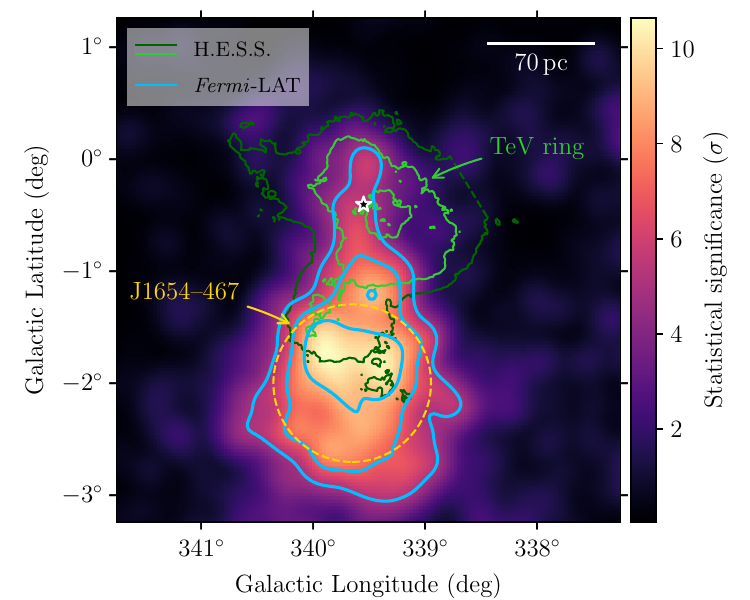}
    \includegraphics[width=8cm]{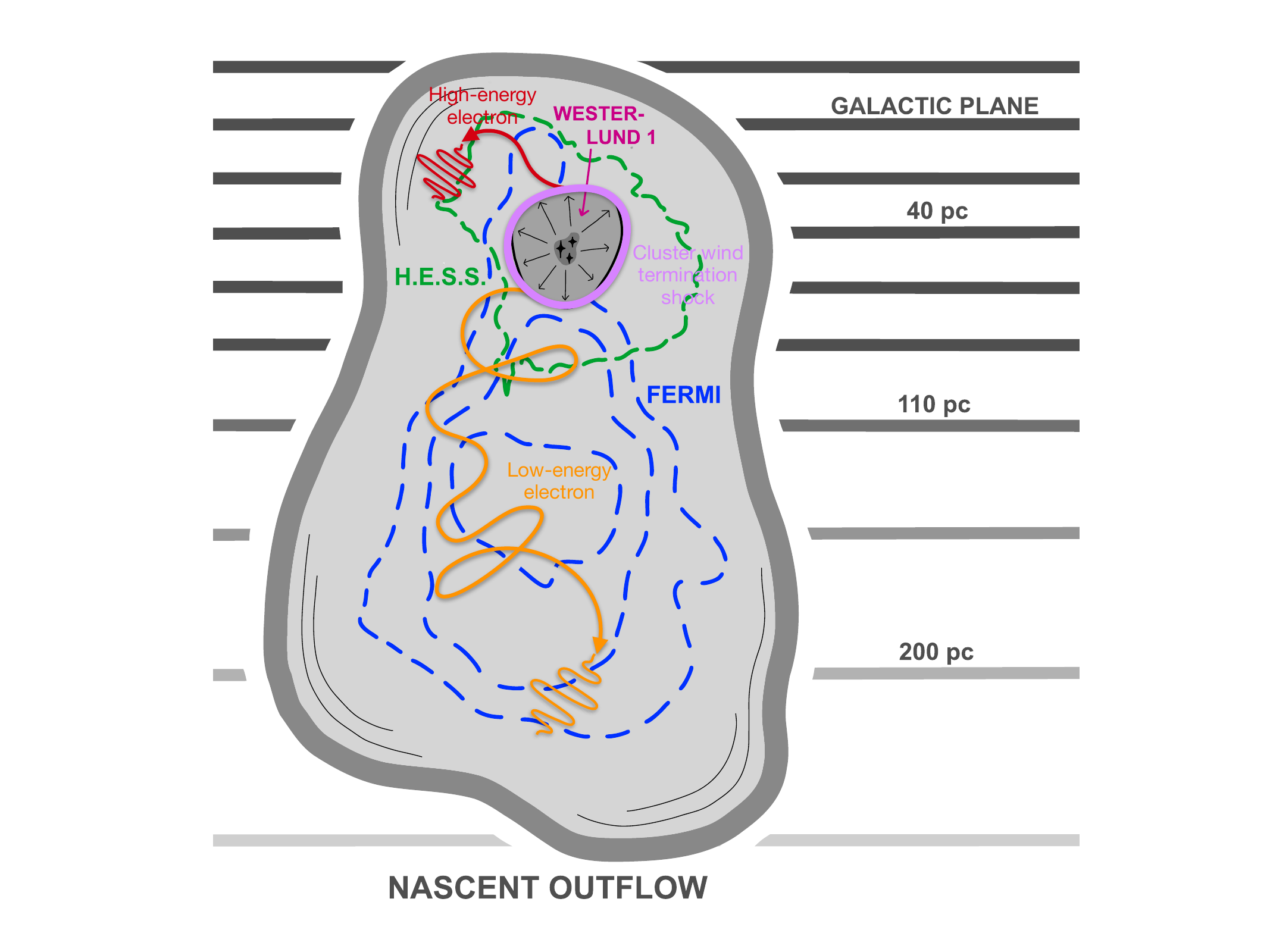}
    \caption{
        \emph{Left:} Significance map ($E>3\,\mathrm{GeV}$) measured with \fermilat.
        Blue lines denote contours at 5/7/9$\sigma$.
        Green contours show the TeV emission measures with \hess; the orange circle shows the best-fit position and extent of the Gaussian spatial model for the newly introduced extended GeV source.
        \emph{Right:} Sketch of the proposed scenario of a nascent outflow.
        Both figures adapted from \cite{LemoineGoumard2025}.
    }
    \label{fig:wd1_outflow}
\end{figure*}

Motivated by the ``bulge'' feature in the TeV emission measured with \hess, as well as a first hint of diffuse GeV \gam-ray emission in the same region \cite{Ohm2013}, a detailed investigation of the region with \fermilat, at energies above 3\,GeV, has recently been presented \cite{LemoineGoumard2025}.
The study revealed a highly extended GeV source (``J1654$-$467'') spanning more than 100\,pc (Fig.~\ref{fig:wd1_outflow} left), which was previously not recognised because the emission was absorbed partly in unidentified catalogue sources and partly in unphysical ``patches'' of the standard \fermilat interstellar emission model.
Interestingly, the source is displaced from -- yet still connected with -- the ring-like TeV emission, into the direction of the ``bulge'' feature.
Furthermore, it is coincident with an underdensity in atomic hydrogen gas, i.e.\ with what appears to be a cavity in the ISM that is less dense by 0.3--0.7\,cm$^{-3}$ compared to neighbouring regions.
The energy required to form such a cavity is of order $10^{50}\,(T\,/\,10^{4}\,\mathrm{K})\,(n\,/\,1\,\mathrm{cm}^{-3})\,\mathrm{erg}$, which is readily provided by the collective cluster wind from \wld.

Based on these findings, the authors propose the scenario depicted in Fig.~\ref{fig:wd1_outflow} (right).
Due to a gradient in the ISM density, the SB around \wld expands asymmetrically, forming a nascent outflow that is directed away from the Galactic plane.
Expanding the model from \cite{Haerer2023}, the \gam-ray emission is assumed to be of leptonic origin, with electrons being accelerated at the cluster WTS.
High-energy electrons, due to their short cooling times, undergo inverse-Compton scattering not far from the WTS, producing the ring-like morphology of the TeV \gam-ray emission.
Low-energy electrons on the other hand can propagate much further and are carried along the nascent outflow, before they generate the offset GeV \gam-ray source.
Because there is no reason to believe that CR protons are not accelerated at the WTS (the lack of hadronic \gam-ray emission mostly being due to low gas densities), it is plausible that protons are also carried along the nascent outflow -- which will thus, once it breaks out of the disk, form a channel for the transport of CRs into the Galactic halo.

Very recently, the \fermilat data analysis has been extended to lower energies ($>$800\,MeV), which revealed additional extended sources that are coincident with molecular clouds that may be tracing the edge of the \wld SB \cite{Tibaldo2026}.

\section{The enigmatic Cygnus region}

\begin{figure}
    \centering
    \includegraphics[width=8cm]{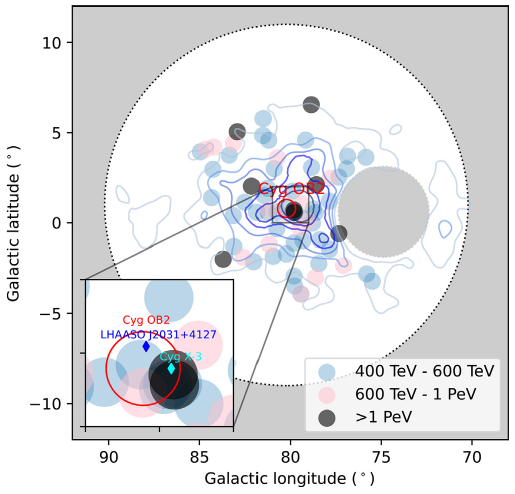}
    \caption{
        A bubble of UHE \gam rays has been detected around the Cygnus OB2 association with LHAASO.
        Taken from \cite{LHAASO_Cygnus_2024}.
    }
    \label{fig:cygnus_pev_bubble}
\end{figure}

Since the discovery with \fermilat of a ``cocoon'' of freshly accelerated CRs around it, the stellar association Cygnus~OB2 is a prime candidate for the acceleration of CRs \cite{FermiLAT_Cygnus_2011}.
A first detailed characterisation of TeV \gam-ray sources in this complicated region was provided by VERITAS \cite{VERITAS2018}.
Further interest has been added by the detection of \gam rays up to energies of 100\,TeV by HAWC \cite{HAWC_Cygnus_2021}, who favour a hadronic origin of the emission.
This was followed by the detection of an extremely extended ($\sim10^\circ$) ``bubble'' of ultra-high-energy (UHE) \gam rays with energies from 400\,TeV up to several PeV with LHAASO \cite{LHAASO_Cygnus_2024} (see Fig.~\ref{fig:cygnus_pev_bubble}).
However, Cygnus~OB2 is not the only plausible counterpart.
In fact, LHAASO has recently reported the detection of PeV photons from the X-ray binary Cygnus~X-3, modulated with its period \cite{LHAASO_CygnusX3_2026} -- but it is unclear to which degree this system could be responsible for the extended bubble of UHE \gam rays.
Cygnus~OB2 therefore remains a viable counterpart.
However, as has been shown through detailed hydrodynamical simulations \cite{Vieu2024}, the scenario must be different from e.g.\ the case of \wld.
This is because, in contrast to \wld, Cygnus~OB2 is not a compact star cluster, but rather a loose association, with its members distributed over $\sim$10\,pc.
This prohibits the formation of a collective cluster wind (and associated WTS), meaning that stellar winds alone accelerate CRs to no more than some ten TeV.
Nevertheless, \cite{Haerer2025} demonstrate that an energetic supernova exploding in the SB environment formed by Cygnus~OB2 can lead to the acceleration of CRs up to PeV energies.

\section[Superbubbles in the Large Magellanic Cloud]{Superbubbles in the Large\\Magellanic Cloud}
\begin{figure*}
    \centering
    \includegraphics[width=14cm]{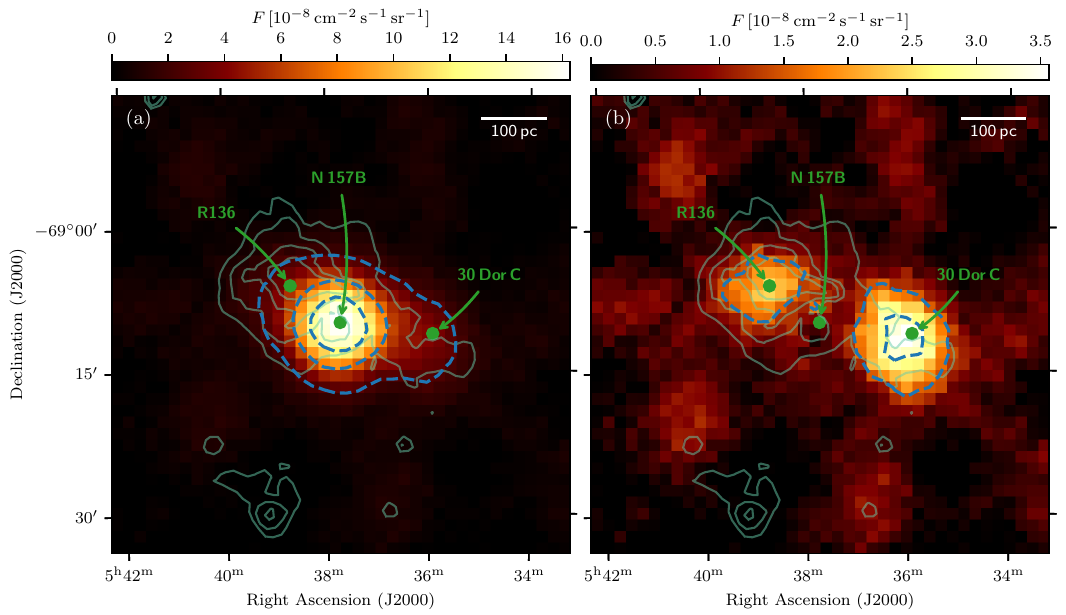}
    \caption{
        \hess \gam-ray flux map of the Tarantular Nebula in the LMC, above an energy of 0.5\,TeV.
        The left panel shows the entire emission, whereas in the right panel the (modelled) contribution from the pulsar wind nebula N~157B has been subtracted.
        Figure adapted from \cite{HESS_LMC_2024}.
    }
    \label{fig:lmc_flux_maps}
\end{figure*}

\begin{figure}
    \centering
    \includegraphics[width=8cm]{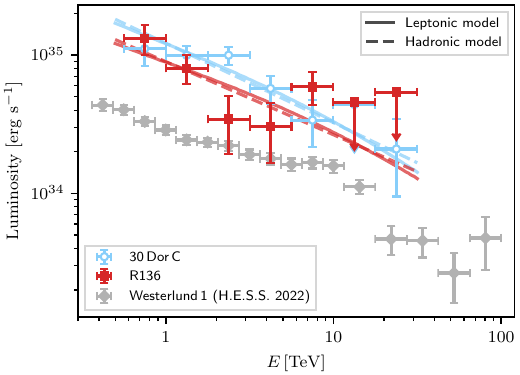}
    \caption{
        \gam-ray luminosities of LMC clusters.
        Taken from \cite{HESS_LMC_2024}.
    }
    \label{fig:lmc_luminosities}
\end{figure}

The Tarantula Nebula, or 30 Doradus, in the Large Magellanic Cloud is one of the most active star-forming regions in the Local Group and host to numerous YMSCs.
Specifically, it contains the SB \tdorc around the stellar association LH90, famously detected in the X-ray domain, as well as R136, a very young (1--2\,Myr) and compact star cluster that is extremely rich in massive stars, featuring $\sim$50 ($\sim$10) stars with $M>10\,M_\odot$ ($M>100\,M_\odot$) within a radius of 0.5\,pc.
A view of 30 Doradus in TeV \gam rays is displayed in Fig.~\ref{fig:lmc_flux_maps} \cite{HESS_LMC_2024}.
Unfortunately, between \tdorc and R136 is the pulsar wind nebula N~157B, an extremely bright \gam-ray source that -- at first glance -- disguises any possible emission from the star clusters.
However, thanks to a careful spectro-morphological modelling of the emission, it was possible to reveal significant, extended emission from both \tdorc and R136, as illustrated in the right panel of Fig.~\ref{fig:lmc_flux_maps}.
While \tdorc was known as a \gam-ray source before, its extension could be measured for the first time.
With a 1-$\sigma$ Gaussian radius of $28\pm6\,\mathrm{pc}$, its size is comparable to the X-ray shell, suggesting a common origin of the X-ray and \gam-ray emission.
R136 is newly detected; a separation between the best-fit position of the source and the location of the YMSC of only $\approx20''$ strongly suggests a connection.
The measured extent (1-$\sigma$ Gaussian radius) of the \gam-ray source of $33\pm8\,\mathrm{pc}$ lies between the radius of the WTS (8.7\,pc) and that of the SB (56\,pc) predicted from a simple expanding SB model, hence offering no clues as to the CR acceleration site at present.
Remarkably, however, the \gam-ray luminosity of both \tdorc and R136, shown in Fig.~\ref{fig:lmc_luminosities}, is more than twice as large as that of \wld, the most massive young star cluster in the Milky Way -- a striking testament to the extraordinariness of these two objects.
A simple spectral modelling of the emission from R136 shows that in a hadronic scenario high ($\sim100\,\mathrm{cm}^{-3}$) gas densities are needed, while a leptonic interpretation yields a power requirement of $\sim5\times 10^{36}\,\mathrm{erg}\,\mathrm{s}^{-1}$ for an ambient magnetic field of $5\mu\mathrm{G}$, which is affordable given an estimated wind power of $\sim10^{39}\,\mathrm{erg}\,\mathrm{s}^{-1}$ from this cluster.

\section{The Galactic ``mini-starburst'' W43}
W43 is a giant H\textsc{ii} region with intense ongoing star formation.
It features a central cluster of OB and Wolf-Rayet stars, which however appears highly extinct due to dense gas and dust along the line of sight.
The region around W43 harbours an enormous amount of both atomic ($M_{H\textsc{i}}\gtrsim 6.6\times 10^6\,M_\odot$ \cite{Bihr2015}) and molecular ($M_{H_2}\sim 7.1\times10^6\,M_\odot$ \cite{NguyenLuong2011}) interstellar gas.
In 2008, \hess announced the detection of the TeV \gam-ray source HESS~J1848$-$018 near W43.
Despite a slight spatial offset between the \gam-ray source and the YMSC, W43 was identified as the most plausible counterpart \cite{HESS_GPS_2018}.
New interest was raised by a recent detection of \gam-ray emission above 100\,TeV from the region by LHAASO, who report an elongated emission region spanning $\sim1^\circ$ along the Galactic plane \cite{LHAASO_W43_2025}.

\begin{figure*}
    \centering
    \includegraphics[width=5.3cm]{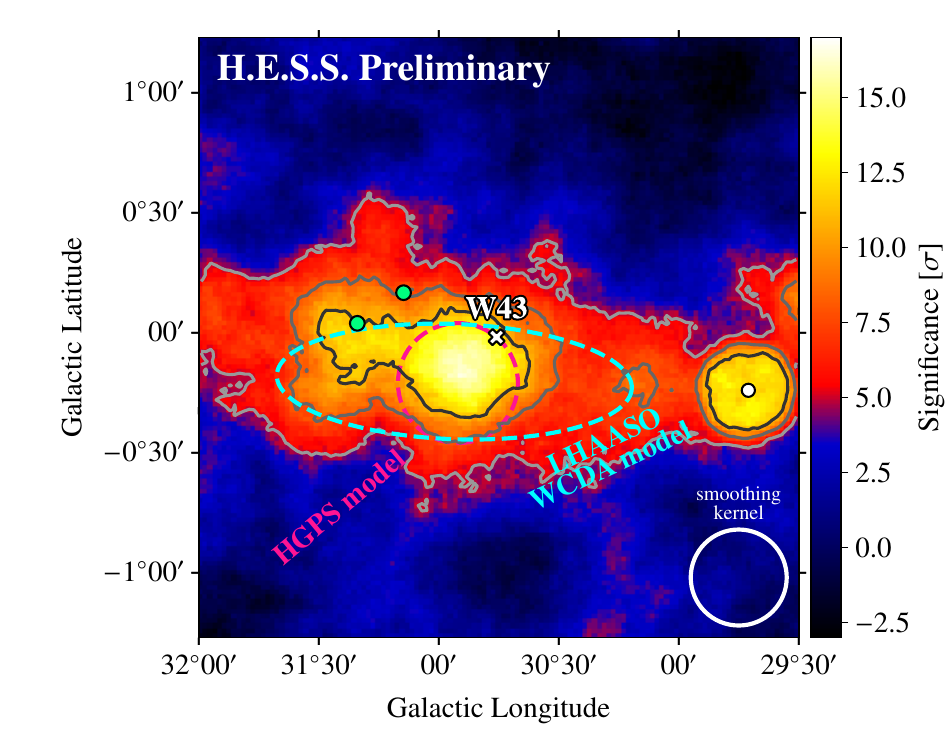}
    \includegraphics[width=5.3cm]{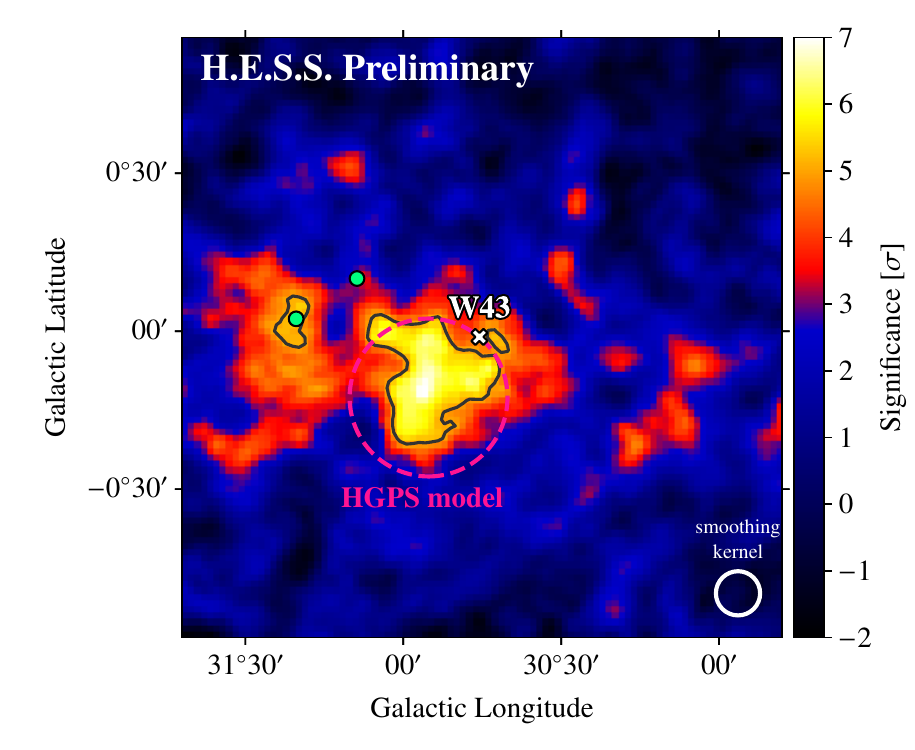}
    \includegraphics[width=5.3cm]{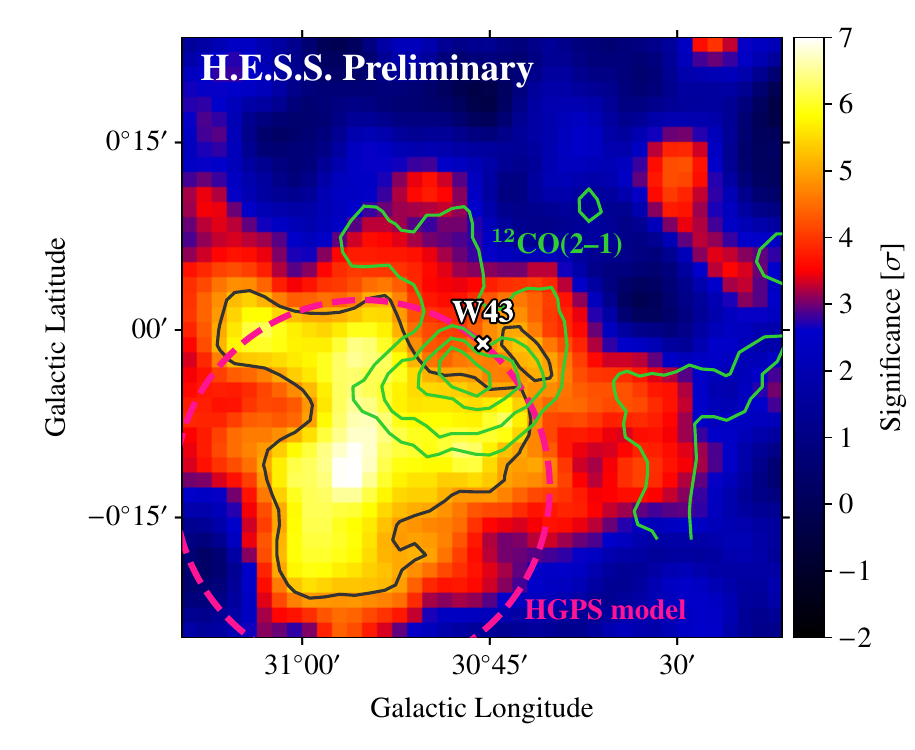}
    \caption{
        \textbf{Preliminary} \hess significance maps for the region around W43.
        The white cross marks the position of the W43 star cluster.
        \emph{Left:} $0.2^\circ$ correlation radius. The extent of the LHAASO WCDA best-fit model is shown in cyan \cite{LHAASO_W43_2025}.
        \emph{Centre:} $0.07^\circ$ correlation radius. The green circles mark the positions of two pulsars from the ATNF catalogue \cite{Manchester2005}.
        \emph{Right:} Zoom-in of the map in the centre panel. The green contours show the location of dense molecular gas as traced by the $^{12}$CO(2--1) transition line \cite{NguyenLuong2011}.
    }
    \label{fig:w43_maps}
\end{figure*}

Following this detection, \hess carried out a new observation campaign in 2025, increasing the total collected exposure on the region by $\sim$50\%.
Significance maps from a preliminary analysis of the full data set are displayed in Fig.~\ref{fig:w43_maps}.
The map on the left has been obtained applying a correlation radius of $0.2^\circ$, to mimic the angular resolution of LHAASO.
This map shows that the morphology of the emission measured with \hess is in agreement with that reported by LHAASO (cyan ellipse).
The second map in the centre uses a correlation radius of $0.07^\circ$, resembling the point-spread function of the instrument.
It reveals some sub-structure, possibly hinting at multiple sources contributing to the total emission (the positions of two relatively powerful pulsars are indicated).
Finally, the map on the right, showing a zoom-in, shows that the \gam-ray emission is not only offset from the star cluster, but also from the densest part of the molecular cloud.
This may be an indication that the cloud is at a slightly different distance along the line of sight compared to the \gam-ray source.
A more detailed investigation of this data set is forthcoming.

\section{Conclusion}
The \gam-ray perspective on YMSCs has undergone a rapid development over the last 10--15 years, firmly establishing that young stellar ecosystems play an important role in the acceleration of Galactic CRs.
With \fermilat, a large number of GeV sources near YMSCs could be uncovered, and stellar winds have been shown to be capable of accelerating CRs.
Several prototypical systems have been studied at TeV energies with \hess: \wld, \tdorc, R136, and W43 -- in addition to clusters not discussed in this article, such as Westerlund~2 \cite{HESS_Wd2_2007,HESS_Wd2_2011} and Cl$^\ast$~1806$-$20 \cite{HESS_Cl1806_2018}.
Meanwhile, with the detection of UHE \gam rays from some systems, the survey instruments HAWC and LHAASO have added yet another dimension.

However, we have only just begun to understand these fascinating environments, and many central questions remain to be answered:
What is the exact acceleration mechanism and where does the acceleration take place?
What are the respective contributions from stellar winds and from supernovae occurring inside the clusters?
Which properties of young stellar ecosystems determine their capability to efficiently accelerate CRs?
What is the maximum energy CRs accelerated in these environments can reach?
And finally, how much do young stellar ecosystems contribute to the flux of Galactic CRs in total?

\section*{Acknowledgements}
I thank the scientific organising committee of Gamma 2026 for inviting me to present this overview, and Lucia H\"arer for providing helpful comments on this manuscript.

\scriptsize
\printbibliography[title={References}]

\end{document}